\documentclass[sigconf]{acmart}

\copyrightyear{2026}
\acmYear{2026}
\setcopyright{cc}
\setcctype{by}
\acmConference[DAI 2026]{The 8th International Conference on Distributed Artificial Intelligence}
{November 29-December 02, 2026}{Hong Kong SAR, China}
\acmBooktitle{The 8th International Conference on Distributed Artificial Intelligence (DAI 2026),
November 29-December 02, 2026, Hong Kong SAR, China}
\acmDOI{10.1145/3872292.3872296}
\acmISBN{979-8-4007-2908-9/2026/11}

\usepackage{algorithm}     
\usepackage{algorithmic}

\newcommand{\carr}{\textsc{CARR}}
\newcommand{\norecall}{\textsc{CARR-NoRecall}}
\newcommand{\bbootstrap}{\textsc{Bootstrap}}
\newcommand{\exactfour}{\textsc{Exact-G4}}
\newcommand{\exactfive}{\textsc{Exact-G5}}
\newcommand{\randomfive}{\textsc{Random-G5}}
\newcommand{\jsfive}{\textsc{JS-G5}}
\newcommand{\exactdense}{\textsc{Exact-B25}}

\begin{document}

\title{Budgeted Guidance Refresh Control: A Paired Throughput--Call Study in Lifelong Multi-Agent Path Finding}

\author{Xiaoxiao Ma}
\affiliation{%
  \institution{Beijing University of Posts and Telecommunications}
  \city{Beijing}
  \country{China}}
\email{maxiaoxiao@bupt.edu.cn}

\author{Quan Fang}
\authornote{Corresponding author.}
\affiliation{%
  \institution{Beijing University of Posts and Telecommunications}
  \city{Beijing}
  \country{China}}
\email{qfang@bupt.edu.cn}

\author{Xiankun Jiang}
\affiliation{%
  \institution{Beijing University of Posts and Telecommunications}
  \city{Beijing}
  \country{China}}
\email{jiangxiankun@bupt.edu.cn}

\begin{abstract}
Lifelong multi-agent path finding (LMAPF) requires robot fleets to serve a continuous stream of goals while maintaining high throughput under changing traffic conditions. Learned global guidance can improve coordination, but existing systems commonly refresh guidance at fixed intervals: frequent refresh wastes generator calls when demand is stable, whereas infrequent refresh can leave guidance stale after workload shifts. We formulate refresh timing as an independent lifecycle-control problem, operationalizing resource use as the number of logical guidance-generator calls, and instantiate it with Context-Aware Refresh and Recall (CARR). Using only online signals---demand change, context similarity, guidance age, and route adoption---CARR chooses among retaining the active guidance, recalling a cached guidance version, and generating a new one. It wraps a frozen CNN guidance generator and a frozen GPIBT planner without retraining either component, isolating the effect of refresh control. We evaluate eight refresh policies on stationary and non-stationary warehouse workloads using paired, policy-independent task streams and 3{,}840 runs organized into 40 independent root clusters. The 26-call periodic reference (\exactdense{}) retains a small mean-throughput advantage over CARR (CARR effect: $-0.80\%$; 95\% CI: $[-1.19\%, -0.40\%]$), so the prespecified 1\% non-inferiority objective is not established. Nevertheless, CARR uses approximately 79\% fewer calls, forms a non-dominated sample-mean throughput--call operating point, and significantly outperforms all five evaluated low-call comparators; historical recall primarily substitutes for fresh generations rather than improving throughput. These results identify guidance refresh timing as a distinct systems-design dimension and provide a reproducible basis for selecting refresh policies within a fixed LMAPF guidance backbone under call constraints.
\end{abstract}



\maketitle

\section{Introduction}

Multi-agent systems often rely on shared coordination artifacts whose refresh
timing couples adaptability to computational cost. Recomputing a shared policy,
schedule, or guidance signal too often expends generator invocations, whereas retaining it
too long can leave many agents coordinated by stale information. We study this
control-plane problem through lifelong multi-agent path finding (LMAPF), where
a fleet repeatedly serves arriving goals without collisions while maintaining
high throughput \cite{ma2017lifelong}. The setting underpins automated
warehouses that coordinate hundreds of robots around continuously arriving
orders \cite{wurman2008warehouses}. Scalable guidance-based solvers separate a
shared, slowly varying coordination signal from fast local motion decisions.
Direction maps, highways, guide paths, and learned guidance graphs shape route
choices to reduce congestion and recurring conflicts
\cite{jansen2008direction,cohen2015highways,chen2024traffic,
ijcai2024p0035}. OnlineGGO advances this approach by conditioning global
guidance on recent traffic and task distributions, but its update interval
still determines a fundamental trade-off between adaptability and
recomputation cost \cite{zang2025online}. Prior OnlineGGO experiments report
that online GPIBT can be up to seven times slower than handcrafted or offline
GPIBT, motivating explicit control of update frequency; our logical-call
count is nevertheless not a wall-clock estimate.

This leaves a distinct control-plane question: \emph{given a fixed guidance
generator and planner, when is another generator invocation warranted?}
Periodic refresh answers this question without observing whether the workload
has actually changed. Refreshing at every opportunity consumes generator calls
even when the active guidance remains appropriate, whereas refreshing rarely
can preserve stale traffic preferences after a workload shift. Moreover, when
demand patterns recur, a previously generated guidance graph may become useful
again. The relevant decision is therefore not merely whether global guidance
is beneficial, but how much throughput each additional generation or
recall action provides.

We isolate this question in an OnlineGGO-style system with a frozen CNN
generator and GPIBT planner. Our controller, Context-Aware Refresh and Recall
(\carr{}), chooses among retaining the active graph, generating a new graph,
and recalling a historical graph.
It uses only signals available at decision time---demand change and context
similarity computed from released-goal endpoint distributions, guidance age,
and route-adoption maturity. The guidance generator, downstream planner,
simulator, and externally fixed, policy-independent task tapes remain
identical across all evaluated policies. This design isolates refresh control
from changes to representation learning, path planning, and workload
generation.

Accordingly, our evaluation separates three questions.

\textbf{RQ1} tests effectiveness against no-refresh and other low-call
policies; 

\textbf{RQ2} characterizes the throughput--call trade-off relative
to \exactdense{}; and 

\textbf{RQ3} determines whether historical
recall improves throughput or primarily substitutes for fresh
generation.

Our contributions are threefold:

\noindent\textbf{(1) Budgeted lifecycle control.}
We formulate guidance refresh as a budgeted, non-anticipatory lifecycle-control
problem. \carr{} instantiates it with explicit hold, generation, installation,
optional recall, and delayed route-adoption semantics.

\noindent\textbf{(2) Paired and auditable evaluation.}
We evaluate eight refresh policies through 3{,}840 runs over 40 independent
root clusters, using externally fixed task tapes, root-cluster-level
inference, multiplicity control, and an auditable complete-run ledger.

\noindent\textbf{(3) Generator-call--throughput characterization.}
We report the complete prespecified outcome and characterize its operating
implications. The primary analysis does not establish the prespecified 1\%
non-inferiority criterion against \exactdense{} (\carr{} minus \exactdense{}:
$-0.80\%$; 95\% CI: $[-1.19\%, -0.40\%]$). Nevertheless, \carr{} averages
5.46 generator calls per run (approximately 79\% fewer than \exactdense{}),
forms a non-dominated sample-mean throughput--call operating point, and
significantly outperforms all five evaluated low-call comparators after
multiplicity correction. Recall is evaluated as a secondary mechanism
ablation rather than the basis of the primary claim.

\begin{figure*}[t]
\centering
\includegraphics[width=\textwidth]{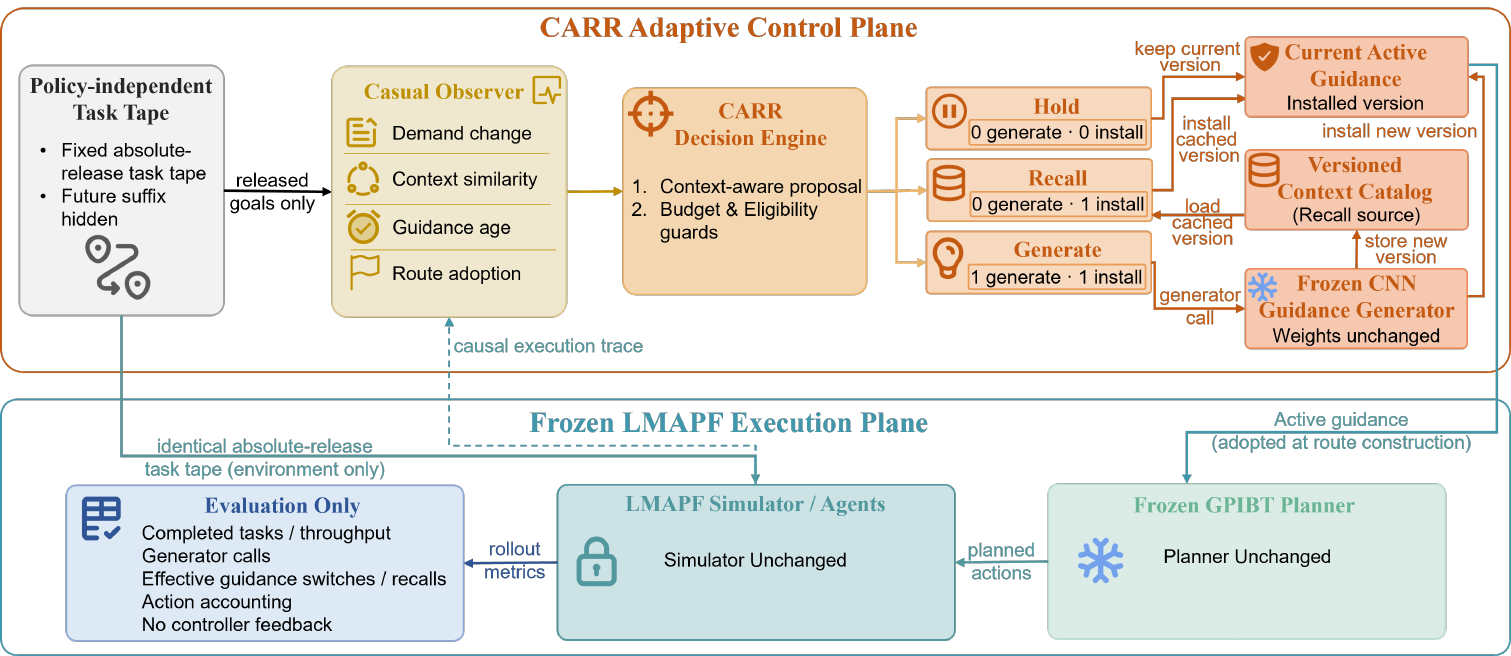}
\caption{System overview of \carr{}. A policy-independent task tape exposes
only released goals to the causal observer, while future releases remain
hidden. At each guidance decision, \carr{} selects among holding the active
version, recalling a cached version, and generating a new version. Recall
loads and installs an immutable catalog entry without invoking the generator;
generation invokes the frozen CNN and both stores and installs its output.
The active guidance version is adopted by the frozen GPIBT planner only when
new routes are constructed. Rollout metrics are used exclusively for
evaluation and do not feed back to the controller.}
\Description{A policy-independent task tape supplies released goals to a
causal observer. The CARR decision engine selects hold, recall, or generate.
Recall loads cached guidance from a versioned context catalog, while
generation invokes a frozen CNN and stores a new version. Installed guidance
is adopted at route construction by a frozen GPIBT planner and simulator.
Evaluation metrics do not feed back to CARR.}
\label{fig:framework}
\end{figure*}

Together, these findings establish guidance refresh timing as a distinct
systems-design dimension and support a bounded generator-call--throughput claim
within one frozen LMAPF backbone, rather than a global comparison of LMAPF
state-of-the-art performance. Figure~\ref{fig:framework} summarizes the
separation between the frozen execution backbone and the adaptive \carr{}
control plane.

The implementation, experiment configurations, and analysis scripts are
publicly available in our
\href{https://github.com/TJ050512/Context-Aware-Refresh-and-Recall}{GitHub repository}.

\section{Related work}

\subsection{Multi-agent path finding and lifelong operation}

Multi-agent path finding (MAPF) computes collision-free paths for multiple
agents and is commonly evaluated using standardized definitions and benchmark
instances \cite{stern2019benchmarks}. Classical approaches include optimal
Conflict-Based Search \cite{sharon2015cbs}, bounded-suboptimal search
\cite{li2021eecbs}, large-neighborhood refinement \cite{li2021mapflns}, and
configuration-space methods such as LaCAM \cite{okumura2023lacam}. Some
learned decentralized methods provide reactive execution, typically without
optimality guarantees \cite{sartoretti2019primal}.

Lifelong MAPF changes the objective from solving a single instance to
sustaining throughput over a continuing stream of assigned goals. Token-passing
methods support online pickup-and-delivery tasks \cite{ma2017lifelong}, PIBT
constructs actions through priority inheritance and backtracking
\cite{ijcai2019p76}, and RHCR repeatedly solves bounded-horizon MAPF instances
\cite{li2021rhcr}. Decentralized learned systems such as PRIMAL2 and Learn to
Follow further emphasize reactive execution and scalability in lifelong
settings \cite{damani2021primal2,skrynnik2024follow}. These methods primarily
determine how agents plan paths and resolve conflicts. Our study addresses a
complementary, upstream question: with a Guided-PIBT (GPIBT) downstream planner
held fixed, how should a shared guidance artifact be refreshed and reused over
time?

\subsection{Global traffic guidance for LMAPF}

Global traffic guidance shapes local route choices so that the collective
motion of independently planned agents produces less congestion. Early
mechanisms include learned direction maps and user-specified highways
\cite{jansen2008direction,cohen2015highways}, while congestion-aware guide
paths optimize routing structure using traffic interactions
\cite{chen2024traffic}. Guidance Graph Optimization (GGO) represents global
guidance through edge-level action costs and optimizes either those costs
directly or a model that produces them \cite{ijcai2024p0035}. A recent
preprint generalizes this representation to mixed edge directions and weights
\cite{zhang2026mixed}.

OnlineGGO conditions generated guidance on recent traffic and task
distributions and integrates it with both direct and guide-path planning
\cite{zang2025online}. Its direct-planning pipeline updates guidance after a
fixed interval of $m$ timesteps, whereas its GPIBT pipeline incorporates
guidance updates into guide-path construction. OnlineGGO also studies how the
choice of $m$ affects adaptability and computation. Thus, prior work already
establishes that online guidance can respond to changing traffic and that its
invocation pattern matters.

Our controlled variable is more specific: the lifecycle policy governing a
fixed generator's outputs. We retain a frozen OnlineGGO-style generator and
GPIBT backbone and, at each eligible decision point, explicitly choose among
retaining the active graph, recalling a cached guidance version, and
generating a new graph. \carr{} therefore studies state-dependent
refresh and reuse under a generator-call budget, rather than proposing a new
guidance representation or retraining the underlying generator.

\subsection{Experience reuse and cached planning artifacts}

Experience reuse has been studied in both motion planning and LMAPF.
Experience Graphs accelerate new motion-planning queries by reusing fragments
of previously computed paths, while lazy validation preserves useful
experience when parts of the environment change
\cite{phillips2012egraphs,berenson2012experience,hwang2015lazy}. In LMAPF,
exRHCR reuses priority relations from preceding windowed MAPF queries to
warm-start subsequent PBS searches, reducing repeated planning effort
\cite{madar2022experience}.

These approaches demonstrate that previously computed information can remain
valuable across related planning queries, but they reuse different artifacts
from \carr{}. Experience Graphs reuse motion-level path fragments, and exRHCR
transfers agent-priority constraints inside the downstream planner. In
contrast, \carr{} versions a fleet-level guidance graph, associates historical
versions with observed workload contexts, and may recall a cached version
without modifying the downstream planner. Recall is therefore treated as an
explicit control-plane action alongside holding and fresh generation, rather
than as a warm start internal to path search.

\subsection{Adaptive computation and update timing}

Periodic updates are simple but cannot condition computation on whether the
operating context has changed. Event-triggered control instead executes
updates when state-dependent conditions are satisfied
\cite{tabuada2007event}. Navigation research has likewise studied learned
replanning times and path-regeneration decisions in dynamic environments
\cite{honda2024when,han2018path}. Within LMAPF, bounded planning time and
failure-handling policies have also been studied as practical systems
constraints \cite{morag2023failures}. These works motivate selective
computation, but they address different controlled objects, objectives, and
problem assumptions.

Recent fleet-management work such as LSMART studies when to invoke a MAPF
planner under concurrent planning and execution, kinodynamic constraints,
communication delay, and failure recovery \cite{yan2026lsmart}. CARR addresses
a complementary control layer: it holds the downstream planner fixed and
governs the lifecycle of a fleet-level guidance artifact. Our evaluation does
not model LSMART's real-execution effects.

Adaptive global-guidance refresh differs from these settings along four
dimensions. First, the refreshed artifact is shared across the fleet and can
influence many agents simultaneously, rather than representing one agent's
path. Second, installation and adoption are distinct: a newly installed
guidance version affects only guide paths constructed after installation,
rather than immediately changing ongoing motion. Third, recurring workloads
make cached recall a meaningful alternative to both retaining the
active version and generating a new one. Finally, unlike learned
replanning-timing policies such as that of Honda et al.\
\cite{honda2024when}, \carr{} is a fixed, non-anticipatory rule-based
controller that wraps a frozen generator and planner. These distinctions
motivate our paired evaluation of throughput and generator calls.

\section{Problem formulation and system semantics}
\label{sec:problem}

\subsection{Fixed-backbone refresh-control task}

Let $G=(V,E)$ be a directed grid graph and let
$\mathcal{A}=\{1,\ldots,n\}$ denote a fleet of agents serving an ongoing
sequence of goals. At each timestep, an agent waits or moves to an adjacent
vertex; vertex conflicts and opposing edge swaps are forbidden. Performance is
measured by the number of goals completed during a fixed scored horizon.

The downstream planner is Guided-PIBT (GPIBT). When constructing a guide path,
it consults a shared directed-edge guidance tensor containing costs for the
four grid directions. A frozen convolutional generator maps the causal
observation history at decision time $t_k$ to a raw tensor,
\begin{equation}
  \widetilde{w}_k
  =
  F_\theta(o_{\leq t_k})
  \in \mathbb{R}^{4\times H_m\times W_m},
  \label{eq:guidance-generator}
\end{equation}
where $H_m$ and $W_m$ are the map dimensions. Invalid directed edges are
masked and the remaining weights are normalized before use by GPIBT. We hold
the generator, checkpoint, planner, simulator, maps, and task streams fixed
and vary only the policy that chooses among holding, recalling, and generating
guidance. This isolates refresh control from representation learning and
downstream planning.

At decision $k$, let $\bar{w}_k$ be the active guidance tensor and let
\begin{equation}
  \mathcal{M}_k
  =
  \left\{
    \bigl(j,w^{(j)},c_j\bigr)
  \right\}_{j=1}^{M_k}
  \label{eq:guidance-memory}
\end{equation}
denote the versioned guidance memory. Each entry contains a generation
identifier $j$, an immutable generated tensor $w^{(j)}$, and the observed
workload context $c_j$ under which it was generated. The refresh policy selects
\begin{equation}
  a_k \in
  \left\{
    \textsc{hold},
    \textsc{generate}
  \right\}
  \cup
  \left\{
    \textsc{recall}(j):j\in\mathcal{M}_k
  \right\}.
  \label{eq:refresh-actions}
\end{equation}

\begin{table}[t]
  \caption{Refresh-control actions after the mandatory bootstrap.}
  \label{tab:refresh-actions}
  \centering
  \small
  \begin{tabular}{lccc}
    \toprule
    Action & Gen.\ call & Installation & Active guidance \\
    \midrule
    Hold        & 0 & 0 & unchanged \\
    Recall$(j)$ & 0 & 1 & cached version $j$ \\
    Generate    & 1 & 1 & newly generated version \\
    \bottomrule
  \end{tabular}
\end{table}

Hold retains the active version. Recall installs a cached version without
invoking $F_\theta$, whereas Generate invokes $F_\theta$, stores a new
immutable entry, and installs it. Thus, Recall and Generate both cause an
installation, but only Generate consumes a generator call.

Every policy performs the same mandatory bootstrap generation at $k=0$.
Given $N$ decision points and a post-bootstrap generation budget $B$, a
feasible policy satisfies
\begin{equation}
  \sum_{k=1}^{N-1}
  \mathbf{1}\!\left[a_k=\textsc{generate}\right]
  \leq B.
  \label{eq:generation-budget}
\end{equation}
The controller is non-anticipatory: it may use only released tasks, observed
traffic, the active guidance state, guidance age, route-adoption information,
and descriptors computed from past observations. Future task releases,
workload-phase labels, and unreleased task information are unavailable.

\subsection{Policy-independent task tapes}

Completion-driven task generation can confound throughput comparisons because
a faster policy may advance its task random-number stream sooner and receive a
different future workload. We remove this feedback by materializing complete
absolute-release task tapes before execution. For agent $i$,
\begin{equation}
  \mathcal{T}_i
  =
  \bigl(
    (g_{i,0},r_{i,0},\ell_{i,0}),
    \ldots,
    (g_{i,L_i-1},r_{i,L_i-1},\ell_{i,L_i-1})
  \bigr),
  \label{eq:task-tape}
\end{equation}
where $g_{i,j}$ is a goal, $r_{i,j}$ its absolute release time,
$\ell_{i,j}$ its task identifier, and $L_i$ the tape length. Initial
positions, goals, releases, and identifiers are identical across paired policy
runs, with equality verified through controller-independent fingerprints.

The workload process contains stationary, abrupt-shift, and recurrent endpoint
distributions. Recurrent demand follows
$A\!\rightarrow\!B\!\rightarrow\!A\!\rightarrow\!B$, allowing a previously
observed context to return. Phase metadata and unreleased tape suffixes are
used only for workload construction and auditing; the controller observes
only released tasks and causal execution history.

\subsection{Generation, installation, and delayed adoption}

We distinguish three events that are otherwise conflated by the term
``refresh.'' A \emph{generation} invokes $F_\theta$ and produces an immutable
tensor with a unique generation ID. An \emph{installation} activates either a
new or cached tensor and creates a new installation version. An
\emph{adoption} occurs when an agent constructs a guide path using the
currently installed version. Recall therefore preserves the generation ID but
creates a new installation version, while Hold changes neither identifier.

Installation does not immediately alter every agent's route. Agents already
following guide paths may retain older versions until their next
route-construction event. Let $\mathcal{A}(t_k)$ be the active agents at
decision $k$, $v_k$ the active installation version, and
$v_i^{\mathrm{route}}(t_k)$ the version used for agent $i$'s latest guide
path. Route-adoption maturity is
\begin{equation}
  m_k^{\mathrm{route}}
  =
  \frac{1}{|\mathcal{A}(t_k)|}
  \sum_{i\in\mathcal{A}(t_k)}
  \mathbf{1}\!\left[
    v_i^{\mathrm{route}}(t_k)=v_k
  \right].
  \label{eq:route-adoption}
\end{equation}
A value near one indicates that most current guide paths use the active
version; a smaller value indicates incomplete propagation through route
construction.

\paragraph{Refresh and adoption clocks.}
OnlineGGO couples guidance recomputation to direct-planning intervals or
guide-path construction \cite{zang2025online}. We instead expose a
\emph{refresh clock}: every $D$ steps, the controller chooses whether to hold,
recall, or generate. The underlying GPIBT \emph{adoption clock} remains
unchanged, so an installed version affects an agent only when its next guide
path is constructed. Separating these clocks makes generator invocation an
explicit budgeted decision without changing how guidance is generated or how
the planner adopts it.

\subsection{Generator-call--throughput objective}

For policy $\pi$, let $C_\pi$ denote scored task completions, $H$ the scored
horizon, $G_\pi$ the number of fresh post-bootstrap generations, and $S_\pi$
the number of effective post-bootstrap guidance switches. Throughput and total
generator calls are
\begin{equation}
  T_\pi=\frac{C_\pi}{H},
  \qquad
  K_\pi=1+G_\pi,
  \label{eq:resource-metrics}
\end{equation}
where the additional call is the common mandatory bootstrap. The studied
operating point is
\begin{equation}
  \left(
    \mathbb{E}[K_\pi],
    \mathbb{E}[T_\pi]
  \right),
  \label{eq:operating-point}
\end{equation}
with fewer calls and higher throughput preferred. Effective switches
$\mathbb{E}[S_\pi]$ are reported separately because Recall can change the
active guidance without invoking the generator.

An evaluated policy is sample-mean point-dominated if another evaluated policy
uses no more mean generator calls and achieves no lower mean throughput, with
at least one strict inequality. This empirical classification does not imply
global Pareto optimality over unobserved policies or other LMAPF systems. The
concrete horizon, decision interval, refresh opportunities, and policy budgets
are specified in Section~\ref{sec:experimental-setup}.

\section{Budgeted guidance lifecycle control}
\label{sec:method}

\carr{} denotes the lifecycle policy evaluated throughout the paper and maps
to the frozen implementation \texttt{context\_memory\_B25}. Its action set is
\begin{equation}
 a_k\in\{\textsc{hold},\textsc{recall}(j),\textsc{generate}\}.
\end{equation}

\subsection{Causal change signal}

\carr{} distinguishes two $4\times4$ spatial representations, both built only from
causally available tasks: a \emph{released-goal distribution} that measures
shifts in incoming demand, used for the change signal below; and an
\emph{active-goal context} that summarizes the currently served workload, used
for historical recall. For the change signal, goals released in the current
trace window are binned into the released-goal histogram with a 0.5 pseudocount
per bin. Row and column indices use equal-width bins; active contexts count one
goal per active agent, retaining multiplicity at shared goals. Let $p_k^f$
average the two most recent non-missing windows and let
$p_k^s$ average up to six preceding non-missing windows. The normalized change
score is
\begin{equation}
 z_k=\operatorname{JS}(p_k^f,p_k^s)/\log 2\in[0,1],
\end{equation}
and is zero when either side is unavailable. Thresholds are computed from
past scores before appending $z_k$, so future tasks, latent phases, and future
rewards cannot influence an earlier action.
The $4\times4$ resolution is a frozen engineering choice intended to retain
coarse spatial localization without creating extremely sparse context bins;
it is not claimed to be optimal.

\subsection{Context catalog and recall}

For each generated graph $j$, \carr{} stores the causal $4\times4$ active-goal
context $c_j$ observed at generation time. With the current active-goal context
$c_k$,
\begin{equation}
 d_{k,j}=\operatorname{JS}(c_k,c_j)/\log 2.
\end{equation}
Let $j_{\mathrm{cur}}$ be the active generation and $j^*$ the nearest inactive
catalog item, breaking equal-distance ties by the smaller generation ID. Recall
is available only if
\begin{equation}
 d_{k,j^*}\leq0.05
 \quad\text{and}\quad
 d_{k,j_{\mathrm{cur}}}-d_{k,j^*}\geq0.02.
\end{equation}
We define the active context to match when
$d_{k,j_{\mathrm{cur}}}\leq0.05$. The controller first proposes an available
historical match; otherwise it generates when maintenance is due, holds on an
active match, or proposes a fresh generation. Maintenance is due after 25
guidance-age windows when $z_k\leq0.20$.

Unlike planner-level reuse, \carr{} recalls fleet-level guidance without
changing the downstream planner, reusing path fragments, or warm-starting
search. This control-plane action replaces a fresh generator invocation with
a cached artifact when a workload context recurs; its purpose is guidance
lifecycle control, not search acceleration.

\subsection{Execution guards and budgets}

A proposed switch is executed only if maintenance is due or the event signal
is at least 0.10 and strictly above the historical 75th percentile after four
history observations. It must also satisfy
$m_k^{\mathrm{route}}\geq0.5$, a six-window minimum gap, at least three
remaining effect windows, and remaining switch budget.
Guidance age counts decision windows since the current installation: it resets
to zero after either generation or recall and increases after each subsequent
hold. The minimum gap is measured since the most recent accepted effective
switch; bootstrap imposes no initial post-bootstrap gap.

Both fresh generations and recalls count as effective switches, and the number
of post-bootstrap switches is capped at $B_{25}=25$. Because every fresh
generation is also a switch, at most 25 post-bootstrap generator calls occur;
including the mandatory bootstrap generation, the total generator-call ceiling
is 26. A recall consumes one switch token but no generator call, whereas a
fresh generation consumes both. This cap is an at-most constraint, not an exact
quota: \carr{} has no catch-up or forced-fill rule and never switches merely to
exhaust unused allowance. Its call count is therefore an outcome of the guards
rather than a fixed budget, and reaches 10 in the 40-root evaluation matrix.
Comparisons with the G4/G5 fixed schedules accordingly bracket \carr{}'s observed
mean; they are not per-run call-matched trials.
The thresholds serve distinct similarity, change-detection, adoption, and
observability roles and were frozen before the 40-root confirmatory study;
their design rationale is given in Appendix~\ref{app:parameter-rationale}.
They are engineering choices rather than estimated or theoretically optimal
parameters. We therefore claim performance for this frozen controller, not
robustness or optimality across threshold settings.
Algorithm~\ref{alg:carr} consolidates one decision window: signal computation,
proposal, execution guard, and budgeted application.

The context-distance cutoff screens historical candidates for similarity to
reduce inappropriate recalls, while the improvement margin discourages
switching for negligible gains in context match. Age and event thresholds
separate scheduled maintenance from responses to observed demand changes.
Route-adoption, minimum-gap, and remaining-window guards give installed
guidance time to affect route construction before another switch and leave
time to observe its effect. These thresholds are functional engineering
choices fixed before Experiment~B, without tuning to its outcomes; the
evaluation concerns the frozen controller's behavior, not threshold optimality.

\begin{algorithm}[t]
\caption{\carr{} decision at guidance window $k$ (\texttt{context\_memory\_B25}).}
\label{alg:carr}
\begin{algorithmic}[1]
\REQUIRE active generation $j_{\mathrm{cur}}$; versioned catalog
  $\{(c_j,w^{(j)})\}$;
  event-score history $\mathcal{H}$; guidance age; switch budget
\STATE $z_k \gets \operatorname{JS}(p^f_k,p^s_k)/\log 2$
  \COMMENT{causal demand-change score}
\STATE $j^\ast \gets \arg\min_{j\,\text{inactive}} d_{k,j}$ if one exists;
  otherwise $j^\ast\gets\bot$
\STATE $\mathit{recall} \gets \textsc{false}$ if $j^\ast=\bot$; otherwise
  $(d_{k,j^\ast}\!\le\!0.05)\wedge
  (d_{k,j_{\mathrm{cur}}}\!-\!d_{k,j^\ast}\!\ge\!0.02)$
\STATE $\mathit{due} \gets (\text{age}\!\ge\!25)\wedge(z_k\!\le\!0.20)$
  \COMMENT{maintenance due}
\IF{$\mathit{recall}$}
  \STATE $\mathit{prop} \gets \textsc{recall}(j^\ast)$
\ELSIF{$\mathit{due}$}
  \STATE $\mathit{prop} \gets \textsc{generate}$
\ELSIF{$d_{k,j_{\mathrm{cur}}}\leq0.05$}
  \STATE $\mathit{prop} \gets \textsc{hold}$
\ELSE
  \STATE $\mathit{prop} \gets \textsc{generate}$
\ENDIF
\STATE $\mathit{trig} \gets \mathit{due} \vee
  (z_k\!\ge\!0.10 \wedge z_k\!>\!Q_{75}(\mathcal{H}) \wedge |\mathcal{H}|\!\ge\!4)$
\STATE $\mathit{ok} \gets \mathit{trig} \wedge (m^{\mathrm{route}}_k\!\ge\!0.5)
  \wedge (\text{gap}\!\ge\!6) \wedge (\text{windows left}\!\ge\!3)
  \wedge (\text{switch budget remains})$
\IF{$\mathit{prop}\in\{\textsc{generate},\textsc{recall}\}$ and
    $\neg\,\mathit{ok}$}
  \STATE $a_k \gets \textsc{hold}$
\ELSE
  \STATE $a_k \gets \mathit{prop}$
\ENDIF
\IF{$a_k = \textsc{generate}$}
  \STATE call $F_\theta$; install fresh graph; spend call $+$ switch token
\ELSIF{$a_k = \textsc{recall}(j^\ast)$}
  \STATE reinstall $w^{(j^\ast)}$; spend switch token only
\ELSE
  \STATE advance simulator with cached tensor
\ENDIF
\STATE append $z_k$ to $\mathcal{H}$
\end{algorithmic}
\end{algorithm}

\section{Experimental design}
\label{sec:experiment}

\subsection{Experimental setup}
\label{sec:experimental-setup}

All policies use the same frozen 3{,}084-parameter OnlineGGO-style CNN
checkpoint and the same pinned GPIBT simulator. No checkpoint parameter,
planner setting, map, initial configuration, or workload-generation rule is
modified across policies.

Each run contains a 200-step warm-up followed by a 2{,}000-step scored
horizon. Guidance decision boundaries occur every 20 steps, yielding 100
scored windows indexed from 0 to 99. At the boundary preceding scored window
0, the mandatory bootstrap generation is installed and recorded as decision
index 0. The evaluated refresh policies subsequently act over the remaining
99 post-bootstrap decision windows, over which their generation schedules and
switch caps are defined.

We cross two warehouse-map families with two target agent densities, producing
the four scenarios in Table~\ref{tab:scenarios}. Agent counts are determined
from the traversable cells of each map and remain fixed across all paired
policies.

\begin{table}[t]
  \caption{Frozen experimental scenarios.}
  \label{tab:scenarios}
  \centering
  \small
  \begin{tabular}{llrr}
    \toprule
    Scenario & Map family & Density & Agents \\
    \midrule
    \texttt{narrow\_r020}  & narrow  & 0.20 & 218 \\
    \texttt{narrow\_r035}  & narrow  & 0.35 & 382 \\
    \texttt{regular\_r020} & regular & 0.20 & 255 \\
    \texttt{regular\_r035} & regular & 0.35 & 447 \\
    \bottomrule
  \end{tabular}
\end{table}

Each scenario is evaluated under stationary, abrupt, and recurrent task
streams. The stationary workload retains one endpoint distribution throughout
the scored horizon. The abrupt workload changes among distinct endpoint
distributions at scored timesteps 500, 1{,}000, and 1{,}500. The recurrent
workload alternates two distributions according to
$A\!\rightarrow\!B\!\rightarrow\!A\!\rightarrow\!B$ at the same boundaries.
Task releases are staggered over a common 110-step per-agent interval. As
described in Section~\ref{sec:problem}, complete absolute-release task tapes
are generated before execution and are identical across policies within each
scenario--root--workload group.

The 40-root confirmatory study uses independent root clusters fixed before
execution. Its
complete matrix contains
\begin{equation}
  8\ \text{policies}
  \times 40\ \text{roots}
  \times 4\ \text{scenarios}
  \times 3\ \text{workloads}
  =3{,}840\ \text{runs}.
  \label{eq:experiment-matrix}
\end{equation}
Every policy therefore has 480 paired runs. Each root contributes all 12
scenario--workload cells for every policy, and the root---not an individual
cell, task, agent, or decision window---is the independent statistical unit.

A preceding 10-root pilot study on the same frozen backbone estimated a mean
\carr{}--\exactdense{} effect of $-0.40\%$, with a 95\% interval of
$[-1.08\%,0.26\%]$, and did not satisfy its internally frozen 1\%
non-inferiority decision rule ($p=.068$). Centered pilot root residuals were used
only in sample-size simulations that motivated increasing the number of
independent roots from 10 to 40. This increase was intended to reduce
root-level interval uncertainty, not to guarantee passage of the decision
rule. The confirmatory study uses 40 fresh roots disjoint from the pilot; the
two studies are reported separately and are never pooled.

\subsection{Compared policies and evaluation criteria}
\label{sec:policies-metrics}

Table~\ref{tab:policies} lists the eight frozen policies. The two exact sparse
schedules isolate the effect of a small fixed number of evenly spaced
generations. \randomfive{} places the same number of generations at
root-keyed random decision windows, while \jsfive{} uses an online
Jensen--Shannon trigger under an at-most-five post-bootstrap generation cap.
\norecall{} is a direct ablation of \carr{}: recall is disabled while its
proposal priorities, event trigger, maintenance rule, and execution guards
remain unchanged.

\exactdense{} is the 26-call periodic reference used in this study. It makes
25 evenly spaced post-bootstrap generations, for 26 total calls including the
mandatory bootstrap. It does not generate at every one of the 99 eligible
post-bootstrap decision windows.

\begin{table*}[t]
  \caption{Evaluated guidance-refresh policies. Total call counts include the
  mandatory bootstrap generation.}
  \label{tab:policies}
  \centering
  \small
  \begin{tabular}{lll}
    \toprule
    Policy & Frozen implementation & Policy definition \\
    \midrule
    \bbootstrap
      & \texttt{bootstrap\_only}
      & Bootstrap once, then hold \\
    \exactfour
      & \texttt{exact\_even\_G4}
      & Four evenly spaced post-bootstrap generations; 5 total calls \\
    \exactfive
      & \texttt{exact\_even\_G5}
      & Five evenly spaced post-bootstrap generations; 6 total calls \\
    \randomfive
      & \texttt{random\_G5}
      & Five root-keyed random post-bootstrap generations \\
    \jsfive
      & \texttt{js\_cap\_G5}
      & Online JS trigger; at most 5 post-bootstrap generations \\
    \exactdense
      & \texttt{exact\_even\_B25}
      & 25 evenly spaced post-bootstrap generations; 26 total calls \\
    \norecall
      & \texttt{context\_no\_reactivation\_B25}
      & \carr{} with recall disabled; the same B25 switch ceiling \\
    \textbf{\carr{}}
      & \texttt{context\_memory\_B25}
      & Hold, recall, or generate; at most 25 post-bootstrap switches \\
    \bottomrule
  \end{tabular}
\end{table*}

The primary performance outcome is the number of tasks completed during the
2{,}000-step scored horizon. Throughput is
\begin{equation}
  T_{\pi,i,c}=\frac{C_{\pi,i,c}}{2{,}000},
  \label{eq:throughput}
\end{equation}
where $C_{\pi,i,c}$ is the completion count for policy $\pi$, root $i$, and
scenario--workload cell $c$. Because every run has the same scored horizon,
completion count and throughput induce identical policy orderings.

Call use is measured by the total number of logical generator calls,
including the mandatory bootstrap call. We additionally report
post-bootstrap generations, historical recalls, and effective guidance
switches. These counts are kept distinct because recall consumes a switch
allowance without invoking the generator. Logical calls are not converted into
wall-clock, energy, or monetary savings.

The primary estimand compares \carr{} with \exactdense{} and asks whether
throughput is preserved within the frozen non-inferiority rule. Secondary
analyses compare \carr{} with the six lower-call or ablation policies, characterize the
sample-mean completion--call operating points, and use the paired
\carr{}--\textsc{NoRecall} contrast to assess the incremental effect of recall.
A policy is sample-mean point-dominated when another evaluated policy has no
more mean generator calls and no fewer mean completed tasks, with at least one
strict inequality. This descriptive Pareto classification is kept separate
from inferential superiority and non-inferiority claims.

\subsection{Statistical analysis}
\label{sec:statistical-analysis}

For focal policy $A$ and comparator $B$, the relative effect within root $i$
averages its 12 scenario--workload cells equally:
\begin{equation}
  d_i(A,B)=
  \frac{1}{12}
  \sum_{c=1}^{12}
  \frac{C_{A,i,c}-C_{B,i,c}}{C_{B,i,c}}.
  \label{eq:root-effect}
\end{equation}
The reported point estimate is the arithmetic mean of the 40 root effects.
We also report root win/tie/loss counts and a two-sided 95\% percentile
interval obtained from 10{,}000 whole-root bootstrap samples
\cite{efron1993bootstrap}. Each bootstrap draw resamples the 40 complete root
clusters with replacement, preserving all 12 paired cells within a selected
root. The frozen bootstrap seed is 20260715.

Superiority uses one-sided paired sign-flip tests at the root level
\cite{good2005permutation}. The test is exact conditional on root-level sign
exchangeability under the corresponding null shift. Exact zeros are omitted;
with $m$ nonzero effects, all $2^m$ signs are counted. For the 40-root
comparisons without ties, $2^{40}\approx1.1\times10^{12}$ assignments are
evaluated exactly by a meet-in-the-middle procedure.

The frozen superiority family compares \carr{} with \bbootstrap{},
\exactfour{}, \exactfive{}, \randomfive{}, \jsfive{}, and \norecall{}.
Their one-sided $p$-values are adjusted together using Holm's step-down
procedure \cite{holm1979}. The \carr{}--\exactdense{} non-inferiority analysis
is a separate singleton hypothesis and is not included in this multiplicity
family.

For non-inferiority, the relative margin is $-1\%$. At the \exactdense{}
mean of 4{,}588.90 completions, this corresponds to about 46 tasks over the
2{,}000-step scored horizon. It was frozen as this study's maximum tolerable
relative loss, not as a universally validated operational threshold. The
shifted sign-flip test is applied to
\begin{equation}
  d_i(\carr,\exactdense)+0.01.
  \label{eq:shifted-ni-effect}
\end{equation}
Under the internally frozen composite decision rule, non-inferiority would be
declared only if all three conditions held:
\begin{enumerate}
  \item the mean relative effect was at least $-0.5\%$;
  \item the bootstrap interval lower bound was strictly above $-1\%$; and
  \item the shifted one-sided exact sign-flip test gave $p<.05$.
\end{enumerate}
The first condition is a conservative, protocol-specific point-estimate gate,
not a general requirement of non-inferiority testing. Failure of any condition
implied failure of the frozen rule \cite{wellek2010noninferiority}.

Because Eq.~\eqref{eq:root-effect} is comparator-normalized, Appendix
\ref{app:posthoc-robustness} reports a post-hoc policy-symmetric log-ratio
sensitivity analysis and a whole-root bootstrap stability check for the
sample-mean frontier. These exploratory checks do not replace the
prespecified estimand, tests, or multiplicity correction.

\paragraph{Integrity.}
All 3{,}840 runs passed the prespecified checks for matrix completeness,
paired-input identity, policy-budget compliance, and trajectory safety.
Detailed attempt ledgers, process and run identities, fingerprints,
stopping-rule checks, and content-hash provenance are reported in
Appendices~\ref{app:execution-audit} and~\ref{app:provenance}.

\section{Results}
\label{sec:results}

\subsection{Integrity and primary non-inferiority result}

All 3{,}840 runs passed the integrity audit. The prespecified primary
objective of the 40-root confirmatory study was not met. On the grand mean,
\carr{} completes 49.29 fewer tasks than \exactdense{}.\footnote{Grand-mean
task and call differences, as well as call reductions, are computed from
unrounded policy means. Relative throughput effects are defined separately by
Eq.~\eqref{eq:root-effect} as means of root-level, cell-wise relative
differences. Displayed values are rounded only for presentation.} Its
root-level relative effect is $-0.80\%$; the 95\% CI is
$[-1.19\%, -0.40\%]$. The shifted exact one-sided test gives $p=.1693$. All
three
prespecified conditions fail: the mean effect is below $-0.5\%$, the interval
lower bound is not strictly above $-1\%$, and the shifted test does not pass
$.05$. The frozen 1\% non-inferiority criterion is therefore not established.
The interval lies entirely below zero, indicating a measurable throughput
deficit on this benchmark; it does not establish that \carr{} preserves
throughput within 1\% of \exactdense{}.

Table~\ref{tab:key-operating-points} places this primary result beside the
operating points for generator calls and throughput that support the secondary
claims.
The prespecified map, scenario, and workload decomposition is reported in
Table~\ref{tab:decomp} and discussed in Section~\ref{sec:discussion}; it is
diagnostic and does not replace the aggregate test.

\begin{table}[t]
\caption{Key sample-mean operating points within the frozen backbone. Calls
include the mandatory bootstrap; frontier membership is descriptive. Bold
marks the proposed method, and underlining marks the highest mean throughput
among the evaluated policies. \exactdense{} is a within-backbone reference,
not a global LMAPF state of the art.}
\label{tab:key-operating-points}
\centering
\small
\begin{tabular}{lrrrr}
\toprule
Policy & Tasks & Calls & Recalls & Frontier \\
\midrule
\bbootstrap{} & 4{,}355.08 & 1.00  & 0.00 & yes \\
\exactfour{}  & 4{,}451.10 & 5.00  & 0.00 & yes \\
\exactfive{}  & 4{,}505.35 & 6.00  & 0.00 & no  \\
\randomfive{} & 4{,}465.94 & 6.00  & 0.00 & no  \\
\jsfive{}     & 4{,}391.32 & 6.00  & 0.00 & no  \\
\exactdense{} & \underline{4{,}588.90} & 26.00 & 0.00 & yes \\
\norecall{}   & 4{,}544.06 & 7.07  & 0.00 & yes \\
\textbf{\carr{}} & \textbf{4{,}539.62} & \textbf{5.46}
  & \textbf{1.74} & \textbf{yes} \\
\bottomrule
\end{tabular}
\end{table}

\subsection{Throughput and generator calls}

\begin{figure*}[t]
\centering
\includegraphics[width=0.82\textwidth]{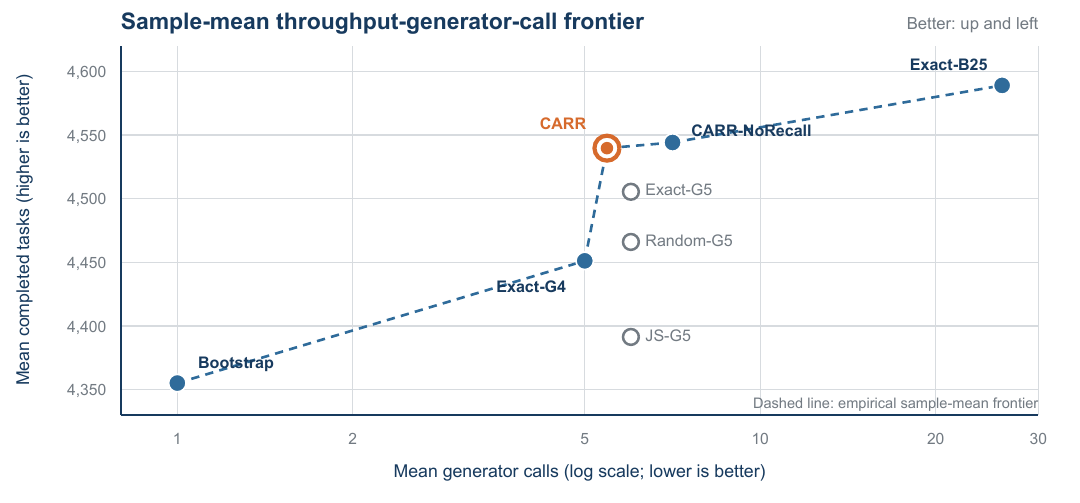}
\caption{Sample-mean throughput--call operating points (\carr{} in orange).
Across 10{,}000 whole-root bootstrap resamples, \carr{} remained non-dominated
in 100\% and point-dominated \exactfive{} in 99.97\%; the displayed frontier
otherwise uses point estimates (Appendix~\ref{app:posthoc-robustness}).}
\Description{Scatter plot of mean completed tasks against mean generator
calls for eight refresh policies. Bootstrap, Exact-G4, CARR, CARR-NoRecall,
and Exact-B25 form the sample-mean frontier. CARR is located at 5.46 calls and
4,539.62 completed tasks, whereas Exact-B25 is located at 26 calls and
4,588.90 completed tasks. The three six-call G5 policies lie below CARR.}
\label{fig:pareto}
\end{figure*}

The prespecified secondary analyses characterize the trade-off between
generator calls and throughput. Figure~\ref{fig:pareto} visualizes the sample
means and
Table~\ref{tab:key-operating-points} reports the main operating points; complete
call-distribution summaries appear in Appendix
Table~\ref{tab:operating-points}. \carr{} completes 4{,}539.62 tasks
with 5.46 total generator calls on average. Its empirical call distribution
is sparse but variable: the median is 5, the 90th percentile is 8, and the
maximum is 10. Its call use is adaptive rather than hard-capped at six
calls: 115 of the 480 CARR runs (24.0\%) exceed six total calls. Thus,
\exactfive{} provides a nearby comparison in mean call use but is not a
per-run call-matched comparator.

Five policies form the sample-mean frontier: \bbootstrap{}, \exactfour{},
\carr{}, \norecall{}, and \exactdense{}. On the two sample means, \carr{}
point-dominates the three six-call G5 controls, although this descriptive
relation does not by itself imply pairwise statistical superiority. Relative
to \exactdense{}, calls decrease from 26 to 5.46, a descriptive reduction of
79.01\%. No corresponding reduction in wall-clock time, energy use, or
monetary cost is claimed.

\subsection{Supported sparse-policy comparisons}

Table~\ref{tab:contrasts} reports the six frozen contrasts, visualized in
Figure~\ref{fig:forest}; the full statistics are in
Appendix~\ref{app:extended-discussion}. After Holm
correction, \carr{} is superior to all five low-call comparators, including
the strongest fixed six-call schedule. It is not superior to \norecall{}
(Holm $p=.925$); an interval crossing zero is not evidence of equality.

\begin{table}[t]
\caption{Root-level \carr{}-minus-comparator effects. CIs are whole-root
bootstrap; bold denotes Holm-significant positive effects. Full statistics
are in Appendix Table~\ref{tab:contrasts-full}.}
\label{tab:contrasts}
\centering
\scriptsize
\setlength{\tabcolsep}{3pt}
\begin{tabular}{lrrr}
\toprule
Comparator & Effect & 95\% CI & Holm $p$ \\
\midrule
\bbootstrap{}
  & \textbf{+4.42\%} & $[3.75\%, 5.07\%]$
  & \textbf{$5.5{\times}10^{-12}$} \\
\exactfour{}
  & \textbf{+2.17\%} & $[1.77\%, 2.59\%]$
  & \textbf{$2.9{\times}10^{-11}$} \\
\exactfive{}
  & \textbf{+0.75\%} & $[0.32\%, 1.18\%]$
  & \textbf{$1.5{\times}10^{-3}$} \\
\randomfive{}
  & \textbf{+1.69\%} & $[1.27\%, 2.11\%]$
  & \textbf{$3.4{\times}10^{-9}$} \\
\jsfive{}
  & \textbf{+3.36\%} & $[2.85\%, 3.87\%]$
  & \textbf{$9.1{\times}10^{-12}$} \\
\norecall{}
  & $-0.11\%$ & $[-0.26\%, 0.03\%]$ & $.925$ \\
\bottomrule
\end{tabular}
\end{table}

\begin{figure*}[t]
\centering
\includegraphics[width=0.88\textwidth]{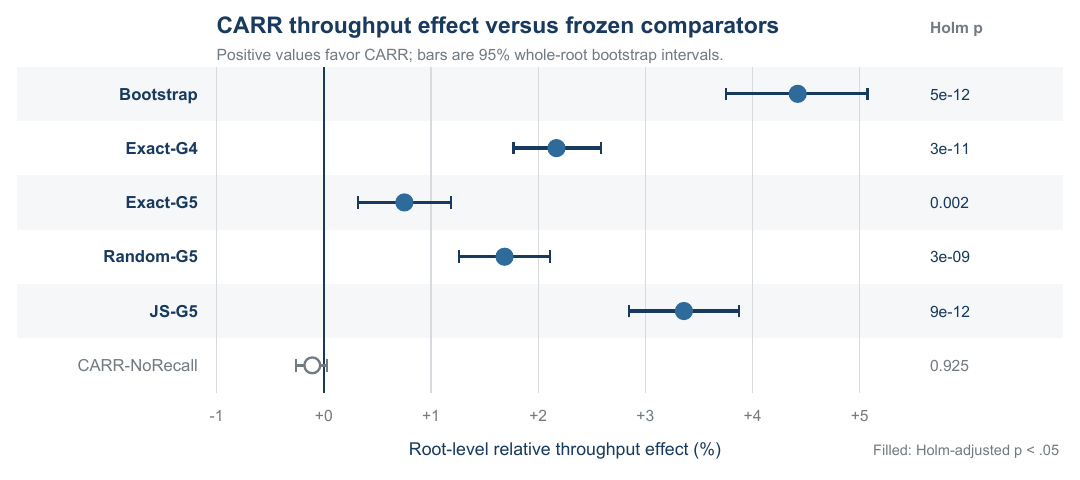}
\caption{Frozen root-level superiority contrasts for \carr{}. Filled points
remain significant after Holm correction; a confidence interval crossing
zero is not evidence of equality.}
\Description{Forest plot of root-level relative-throughput effects of CARR
against six comparators. Confidence intervals against Bootstrap, Exact-G4,
Exact-G5, Random-G5, and JS-G5 lie above zero and remain significant after
Holm correction. The CARR-NoRecall interval crosses zero.}
\label{fig:forest}
\end{figure*}

\subsection{What does historical recall contribute?}

Against \norecall{}, \carr{} has a mean effect of $-0.108\%$ (95\% CI:
$[-0.257\%,0.029\%]$; Holm $p=.925$), so no aggregate throughput benefit is
detected. Recall instead substitutes for fresh generation: total calls fall
from 7.07 to 5.46 (22.8\%) and post-bootstrap generations from 6.07 to 4.46
(26.6\%). Its 1.74 recalls per run raise effective switches only from 6.07 to
6.20. These resource counts are descriptive.

Workload diagnostics are in Appendix~\ref{app:extended-discussion}; no
confirmatory subgroup test was prespecified. The supported claim is therefore
narrow: recall replaces some generations without detected throughput gain.

\section{Discussion and limitations}
\label{sec:discussion}

Abrupt shifts and \texttt{regular\_r035} expose regimes needing stronger
detection or larger budgets; evidence remains bounded to one backbone. A
lightweight development-tuned gate reused \carr{}'s recall and memory logic,
using 4.83 versus 5.38 total generator calls on held-out development seeds
with a $-1.07\%$ root-level mean throughput effect (exploratory one-sided
root sign-flip $p=.91$; Appendix~\ref{app:learned-controller}). This check is
not confirmatory.

Table~\ref{tab:decomp} is diagnostic: no subgroup confirmatory tests were
prespecified, so its estimates cannot establish independent confirmatory
superiority or non-inferiority claims.

\begin{table}[t]
\caption{Prespecified decomposition of the primary non-inferiority effect
(\carr{} minus \exactdense{}). Negative values favor \exactdense{};
``Effect'' is the mean relative throughput difference over the constituent
paired cells.}
\label{tab:decomp}
\centering
\small
\begin{tabular}{lrrr}
\toprule
Subgroup & Cells & Task $\Delta$ & Effect \\
\midrule
\multicolumn{4}{l}{\emph{By map}}\\
\quad narrow  & 240 & $-24.07$ & $-0.41\%$ \\
\quad regular & 240 & $-74.50$ & $-1.19\%$ \\
\addlinespace
\multicolumn{4}{l}{\emph{By scenario}}\\
\quad \texttt{narrow\_r020}  & 120 & $-17.83$  & $-0.44\%$ \\
\quad \texttt{narrow\_r035}  & 120 & $-30.32$  & $-0.37\%$ \\
\quad \texttt{regular\_r020} & 120 & $-30.96$  & $-0.68\%$ \\
\quad \texttt{regular\_r035} & 120 & $-118.04$ & $-1.71\%$ \\
\addlinespace
\multicolumn{4}{l}{\emph{By workload}}\\
\quad stationary & 160 & $-20.61$ & $-0.31\%$ \\
\quad recurrent  & 160 & $-49.57$ & $-0.76\%$ \\
\quad abrupt     & 160 & $-77.68$ & $-1.33\%$ \\
\midrule
Overall & 480 & $-49.29$ & $-0.80\%$ \\
\bottomrule
\end{tabular}
\end{table}

\carr{} is a resource-aware refresh controller, not a throughput-equivalent
replacement. Costly generation, recurring contexts, and tolerable throughput
loss may favor its low-call operating point. Rapid changes, short adaptation
windows, or strict loss tolerance may favor aggressive refresh. This
interpretation is limited to the evaluated workloads and frozen backbone.

Two development-only diagnostics add context. With \exactfive{}'s cap of
six total calls, \texttt{CARR-G5Cap} averaged 5.00 versus 6.00 calls; its
root-averaged effect was $+0.83\%$ across ten development roots (seven
positive; Appendix~\ref{app:call-matched}). Unequal realized use makes this
neither a per-run call-matched trial nor confirmatory evidence. Separately,
perturbing four frozen thresholds one at a time on \texttt{narrow\_r020}
left every \carr{}--\exactdense{} effect negative, with a maximum departure
of 0.637 percentage points from the frozen effect
(Appendix~\ref{app:parameter-rationale}). This local check establishes neither
broad robustness nor parameter optimality. Neither diagnostic entered model
selection, the frozen Experiment~B matrix, or its multiplicity-controlled tests.

\section{Conclusion}
\label{sec:conclusion}

Across 3{,}840 audited paired runs on a frozen CNN+GPIBT backbone, \carr{}
averages 5.46 calls (79.01\% fewer than \exactdense{}), forms a non-dominated
operating point, and outperforms all five low-call comparators. \exactdense{}
retains a 0.80\%
advantage (95\% CI: $[-1.19\%,-0.40\%]$), so 1\% non-inferiority is not
established; recall has no detected throughput gain.

Refresh timing is therefore an explicit control-plane choice under call
constraints. Within the stated logical-call and backbone limits, \carr{} is
an auditable low-call alternative, not a throughput-equivalent or global-SOTA
method. Future work should measure real resource costs and test adaptive
refresh across backbones and workloads.

\begin{acks}
This work was supported by the Beijing Natural Science Foundation (JQ24019), the National Natural Science Foundation of China (No. 62576047), the CIPS-SMP-Zhipu Large Model Fund (No. CIPS-SMP20250313), and the Open Fund of the Key Laboratory for Civil Aviation Collaborative Air Traffic Management Technology and Applications (No. 2025-001).
\end{acks}

\clearpage
\bibliographystyle{ACM-Reference-Format}
\bibliography{references}

\clearpage
\appendix

\section{Extended discussion and scope}
\label{app:extended-discussion}

\begin{table*}[t]
\caption{Complete sample-mean operating points and call distributions. Calls
include the mandatory bootstrap. Frontier membership concerns the two point
estimates, not statistical dominance. Rows are ordered by mean calls; \carr{}
is shown in bold.}
\label{tab:operating-points}
\centering
\small
\begin{tabular}{lrrrrrrc}
\toprule
Policy & Tasks & Mean calls & Median & P90 & Max & Mean recalls & Frontier \\
\midrule
\bbootstrap{} & 4{,}355.08 & 1.00  & 1.0  & 1  & 1  & 0.00 & yes \\
\exactfour{}  & 4{,}451.10 & 5.00  & 5.0  & 5  & 5  & 0.00 & yes \\
\textbf{\carr{}} & \textbf{4{,}539.62} & \textbf{5.46}
  & \textbf{5.0} & \textbf{8} & \textbf{10} & \textbf{1.74}
  & \textbf{yes} \\
\exactfive{}  & 4{,}505.35 & 6.00  & 6.0  & 6  & 6  & 0.00 & no  \\
\randomfive{} & 4{,}465.94 & 6.00  & 6.0  & 6  & 6  & 0.00 & no  \\
\jsfive{}     & 4{,}391.32 & 6.00  & 6.0  & 6  & 6  & 0.00 & no  \\
\norecall{}   & 4{,}544.06 & 7.07  & 7.0  & 10 & 13 & 0.00 & yes \\
\exactdense{} & 4{,}588.90 & 26.00 & 26.0 & 26 & 26 & 0.00 & yes \\
\bottomrule
\end{tabular}
\end{table*}

\begin{table*}[t]
\caption{Complete root-level contrast statistics for \carr{} minus each
comparator. Positive values favor \carr{}. Intervals are whole-root bootstrap
intervals; W/T/L denotes root-level wins, ties, and losses.}
\label{tab:contrasts-full}
\centering
\small
\begin{tabular}{lrrrrrr}
\toprule
Comparator & Task $\Delta$ & Mean effect & 95\% CI & W/T/L
           & Raw $p$ & Holm $p$ \\
\midrule
\bbootstrap{}
  & +184.54 & \textbf{+4.42\%} & $[3.75\%, 5.07\%]$
  & 40/0/0 & $9.1{\times}10^{-13}$ & \textbf{$5.5{\times}10^{-12}$} \\
\exactfour{}
  & +88.52 & \textbf{+2.17\%} & $[1.77\%, 2.59\%]$
  & 37/0/3 & $7.3{\times}10^{-12}$ & \textbf{$2.9{\times}10^{-11}$} \\
\exactfive{}
  & +34.26 & \textbf{+0.75\%} & $[0.32\%, 1.18\%]$
  & 28/0/12 & $7.7{\times}10^{-4}$ & \textbf{$1.5{\times}10^{-3}$} \\
\randomfive{}
  & +73.68 & \textbf{+1.69\%} & $[1.27\%, 2.11\%]$
  & 36/0/4 & $1.1{\times}10^{-9}$ & \textbf{$3.4{\times}10^{-9}$} \\
\jsfive{}
  & +148.30 & \textbf{+3.36\%} & $[2.85\%, 3.87\%]$
  & 39/0/1 & $1.8{\times}10^{-12}$ & \textbf{$9.1{\times}10^{-12}$} \\
\norecall{}
  & $-4.44$ & $-0.11\%$ & $[-0.26\%, 0.03\%]$
  & 18/0/22 & $.925$ & $.925$ \\
\bottomrule
\end{tabular}
\end{table*}

\paragraph{Diagnostic decompositions.}
The throughput deficit relative to \exactdense{} is not uniform across the
evaluation matrix. It is largest under abrupt workloads ($-1.33\%$) and in
the high-density \texttt{regular\_r035} scenario ($-1.71\%$), suggesting that
rapid distribution shifts and severe congestion leave less tolerance for
delayed regeneration. These decompositions were not assigned separate
confirmatory tests and should therefore be treated as diagnostic rather than
confirmatory evidence. They nevertheless motivate more responsive change
detection and budgets that adapt to estimated congestion or workload-shift
severity.

The workload-specific CARR--NoRecall contrasts are similarly descriptive.
The effect is $+0.222\%$ under recurrent demand, $-0.183\%$ under abrupt
demand, and $-0.363\%$ under stationary demand. These results do not establish
workload-specific superiority, but they suggest that recall may be more useful
when previously encountered demand patterns recur. Improved context
representations should therefore be evaluated against the present
distribution-based catalog.

\paragraph{Controller-parameter rationale.}
\label{app:parameter-rationale}
The controller thresholds were assigned functional roles before
Experiment~B. The context-distance cutoff admits only close historical
matches, while the improvement margin prevents switching to a cached version
that is only marginally closer than the active one. Age and event thresholds
cover scheduled maintenance and observed demand change, respectively. The
route-adoption, minimum-gap, and remaining-window guards prevent another
switch before the installed version can propagate through route construction
and produce an observable effect. Finally, the B25 cap gives \carr{} and
\exactdense{} the same maximum number of post-bootstrap switches. These
values were frozen before the fresh-root matrix and were not selected using
Experiment~B outcomes. Likewise, the $4\times4$ spatial resolution was fixed
before Experiment~B to balance coarse localization against sparse bins. No
threshold sweep or representation-resolution sensitivity study was included
in the confirmatory matrix. Accordingly, the reported results establish the
operating behavior of the frozen controller only; they do not establish that
its thresholds or spatial discretization are optimal or broadly robust.

\paragraph{Threshold sensitivity.}
On the \texttt{narrow\_r020} development setting (ten development roots and
three workloads per variant), we varied four thresholds one at a time around
their frozen values while keeping all confirmatory roots untouched.
Table~\ref{tab:threshold-sensitivity} reports the resulting root-averaged
\carr{}--\exactdense{} effects. All remained negative, ranging from
$-0.243\%$ to $-0.949\%$, versus $-0.881\%$ at the frozen setting; the maximum
absolute departure from the frozen effect was 0.637 percentage points when
computed from the unrounded effects. Thus,
none of these local perturbations reversed the dense-reference ordering. This
development-only check neither selects a new setting nor establishes
robustness beyond the tested map, density, and threshold neighborhood.

\begin{table}[t]
\caption{Development-only, one-at-a-time threshold sensitivity on
\texttt{narrow\_r020}. Effects are \carr{} minus \exactdense{} and average
ten development roots across three workloads.}
\label{tab:threshold-sensitivity}
\centering
\small
\begin{tabular}{lrr}
\toprule
Setting & Value & Effect \\
\midrule
Frozen controller & --- & $-0.881\%$ \\
Context cutoff (low) & 0.03 & $-0.594\%$ \\
Context cutoff (high) & 0.08 & $-0.795\%$ \\
Event threshold (low) & 0.05 & $-0.863\%$ \\
Event threshold (high) & 0.15 & $-0.613\%$ \\
Minimum gap (low) & 4 & $-0.243\%$ \\
Minimum gap (high) & 8 & $-0.949\%$ \\
Maintenance age (low) & 15 & $-0.392\%$ \\
Maintenance age (high) & 35 & $-0.798\%$ \\
\midrule
Maximum absolute change (unrounded) & --- & 0.637 pp \\
\bottomrule
\end{tabular}
\end{table}

\paragraph{Call-budget comparability.}
\carr{} averages 5.46 total generator calls, but its allocation is adaptive:
24.0\% of runs exceed six calls. \exactfour{} and \exactfive{} bracket its
average call use but are not per-run call-matched controls, whereas the B25
ceiling limits effective switches rather than requiring a fixed number of
generations. The comparisons therefore characterize frozen policies under
their operational contracts, not performance at identical call counts in
every run.

\paragraph{Coordination-system relevance.}
The object controlled by \carr{} is a shared guidance artifact that can affect
many agents, although agents adopt an installed version only when new routes
are constructed. Generation identifiers, installation versions, and
route-adoption maturity make this delayed influence observable. This
control-plane perspective may also be relevant to distributed systems in
which an expensive shared policy, plan, or coordination signal is updated
less frequently than local actions. The current experiments, however, do not
empirically establish transfer beyond the evaluated LMAPF backbone.

\paragraph{External validity.}
The study fixes one 3{,}084-parameter CNN checkpoint, one GPIBT-style planner,
two related warehouse maps, two agent densities, and three synthetic workload
families. It neither compares complete external LMAPF systems nor establishes
global state-of-the-art performance. Different guidance representations,
planners, maps, task-assignment mechanisms, and congestion regimes may produce
different throughput--call frontiers. Evaluation on additional backbones,
larger map families, and real warehouse traces is required before broader
deployment claims can be made.

\paragraph{Resource interpretation.}
Generator calls are logical resource counts defined by the frozen protocol.
We did not obtain controlled serial measurements of wall-clock latency, GPU
time, energy consumption, or monetary cost. The observed reduction in calls
must therefore not be interpreted as a proportional reduction in any of these
physical resource measures. Such a conversion would require isolated timing
and energy measurements on a controlled execution platform.

\paragraph{Diagnostic generator-duration records.}
The Experiment~B artifacts record 30{,}015 generator calls and a diagnostic
pooled aggregate of 0.0125 generator seconds per call. The corresponding recorded
generator-only means are 0.0713 seconds per \carr{} run and 0.3117 seconds per
\exactdense{} run. However, the matrix was executed concurrently, and every
run was explicitly marked \texttt{timing\_evidence\_valid=false} by the frozen
protocol. We therefore retain these values only as instrumentation diagnostics,
not as controlled latency, speedup, energy, or monetary-cost evidence.
Observation construction, installation, planning, and simulator time are not
included in these generator-only records.

\paragraph{Statistical interpretation.}
Inference is based on 40 independent root clusters; the 3{,}840 completed runs
are not 3{,}840 independent replicates. Increasing the number of roots
relative to the earlier A2 experiment narrows uncertainty but does not
establish non-inferiority: the Experiment~B interval remains partly below the
$-1\%$ margin and entirely below zero. Membership in the reported frontier is
defined using grand sample means and is descriptive rather than an
uncertainty-aware Pareto-dominance test. Likewise, the workload and scenario
decompositions are diagnostic analyses rather than separately powered
confirmatory comparisons.

\section{Post-hoc robustness checks}
\label{app:posthoc-robustness}

The following analyses were added after the prespecified Experiment~B
analysis to assess estimator and frontier sensitivity and are strictly
exploratory. They reuse the
same completed 40-root matrix, introduce no new runs, and do not alter the
primary non-inferiority decision or the multiplicity-controlled superiority
family.

To check dependence on the comparator-normalized estimand in
Eq.~\eqref{eq:root-effect}, we define the policy-symmetric root statistic
\begin{equation}
  \ell_i(A,B)=\frac{1}{12}\sum_{c=1}^{12}
  \log\!\left(\frac{C_{A,i,c}}{C_{B,i,c}}\right)
  \label{eq:log-ratio-sensitivity}
\end{equation}
and transform its across-root mean to
$100\{\exp(\overline{\ell})-1\}\%$. Table~\ref{tab:log-ratio-sensitivity}
uses 10{,}000 whole-root bootstrap resamples (seed 20260803). The qualitative
conclusions are unchanged: \exactdense{} retains higher throughput, \carr{} remains
above each evaluated low-call comparator, and the CARR--NoRecall interval
includes zero.

\begin{table}[t]
\caption{Post-hoc policy-symmetric log-ratio sensitivity. Positive effects
favor \carr{}; intervals are exploratory whole-root bootstrap intervals.}
\label{tab:log-ratio-sensitivity}
\centering
\small
\begin{tabular}{lrr}
\toprule
Comparator & Effect & 95\% CI \\
\midrule
\bbootstrap{} & $+4.18\%$ & $[+3.56\%,+4.80\%]$ \\
\exactfour{}  & $+2.04\%$ & $[+1.63\%,+2.45\%]$ \\
\exactfive{}  & $+0.63\%$ & $[+0.21\%,+1.06\%]$ \\
\randomfive{} & $+1.53\%$ & $[+1.12\%,+1.93\%]$ \\
\jsfive{}     & $+3.08\%$ & $[+2.58\%,+3.57\%]$ \\
\norecall{}    & $-0.13\%$ & $[-0.28\%,+0.02\%]$ \\
\exactdense{} & $-0.94\%$ & $[-1.32\%,-0.56\%]$ \\
\bottomrule
\end{tabular}
\end{table}

We also recomputed the empirical frontier within each of 10{,}000 whole-root
bootstrap resamples. \bbootstrap{}, \exactfour{}, \carr{}, and \exactdense{} were
non-dominated in every resample; CARR-NoRecall was non-dominated in 92.81\%,
and Exact-G5 in 0.04\%, while Random-G5 and JS-G5 were never non-dominated.
CARR point-dominated Exact-G5 in 99.97\% of resamples and Random-G5 and JS-G5
in every resample. These frequencies quantify stability of the eight-policy
sample-mean frontier only; they neither establish global Pareto optimality nor
constitute a formal uncertainty-aware dominance test. Exploratory whole-root
bootstrap intervals for call differences were $[-20.62,-20.46]$ calls for
\carr{} minus \exactdense{} and $[-1.72,-1.51]$ calls for \carr{} minus \norecall{},
supporting the descriptive call-reduction statements without converting
logical calls into physical cost.

\section{Development-tuned controller comparison}
\label{app:learned-controller}

To probe whether a lightweight development-tuned alternative could improve the frozen
rule, we evaluated a two-parameter final hold/generate gate while reusing
\carr{}'s recall, memory, score, and budget machinery. At an eligible decision,
the gate accepts exactly when
$s_k>\alpha q_k+\beta$, where $s_k$ is the causal change score and $q_k$ is
the running score threshold. Six $(\alpha,\beta)$ candidates were compared on
development seeds 17--20; the selected pair $(1.00,0.02)$ was then frozen and
evaluated on held-out development seeds 21--26 over all four scenarios and
three workloads. No confirmatory root was used for selection or evaluation.

The tuned gate and rule used 4.83 and 5.38 mean total generator calls,
respectively, and 6.51 and 6.50 mean effective post-bootstrap switches.
Its root-averaged throughput effect relative to the rule was $-1.07\%$; four
of six held-out roots were negative, and an exploratory one-sided exact root
sign-flip test gave $p=.91$. At the representation level,
the four intuitive raw signals---demand change, guidance age, route adoption,
and context distance---were insufficient to reproduce rule acceptance
(seed-grouped cross-validated AUC $0.52$). A separate imitation diagnostic
using the rule's causal state, especially score relative to its running
threshold, achieved $98.2\%$ decision agreement. This is not evidence that the gate
learned a throughput-optimal policy.

Within this small development-tuned family, we therefore found no stable
online improvement over the frozen rule. The comparison is exploratory, does
not bound richer learned lifecycle controllers, and does not alter any
confirmatory analysis. Scripts and result summaries are archived under
\path{carr_rl_lite_exp/} in the supplementary artifact.

\section{Development-only hard-cap comparison}
\label{app:call-matched}

\carr{} averages 5.46 calls but exceeds six total calls in 24.0\% of runs, so
it is not per-run call-matched to \exactfive{}. As a descriptive check, we
evaluated \texttt{CARR-G5Cap}, which retains \carr{}'s recall machinery but
caps fresh post-bootstrap generations at five, giving the same maximum of six
total generator calls as \exactfive{}. Across ten development roots, four
scenarios, and three workloads, every capped run respected this ceiling. Its
realized mean was 5.00 calls rather than \exactfive{}'s fixed 6.00, and its
root-averaged throughput effect relative to \exactfive{} was $+0.83\%$ (seven
of ten root effects were positive). Because realized call counts were unequal
and the check was development-only, this is neither a per-run call-matched
trial nor a confirmatory superiority result.

\section{Execution audit summary}
\label{app:execution-audit}

\begin{table}[ht]
\caption{Frozen Experiment~B integrity audit.}
\label{tab:experiment-b-audit}
\centering
\small
\begin{tabular}{lr}
\toprule
Audit item & Result \\
\midrule
Required runs & 3{,}840/3{,}840 \\
Started/completed attempts & 3{,}840/3{,}840 \\
Unique process instances & 3{,}840 \\
Unique canonical run UUIDs & 3{,}840 \\
Unique bare PIDs (non-gating) & 3{,}829 \\
Method failures/retries & 0 \\
Planner timeouts & 0 \\
Selective/timeout deletions & 0 \\
Safety, pairing, and budgets & all pass \\
\bottomrule
\end{tabular}
\end{table}

Each policy arm ran in a fresh process. Append-only attempt ledgers associated
every arm with its process instance, canonical run UUID, scenario, root,
workload, paired-input fingerprints, safety state, and output hash. Before
statistical analysis, the audit required the exact 3{,}840-run Cartesian
product, exactly one recorded start and completion for every arm, and no
unrecorded replacement, deletion, or selective retry.

Within each of the 480 scenario--root--workload groups, all eight policies were
required to have identical task-tape, release-projection, and reset-observation
fingerprints. Generator-call and guidance-switch counters were independently
checked for conservation and compliance with the frozen policy contracts.
Trajectory audits required zero vertex collisions, opposing edge swaps,
invalid moves, planner timeouts, and unresolved simulator-invariant
violations.

Experiment~B used 40 fresh roots disjoint from the earlier ten-root A2
experiment. A2 informed sample-size planning but contributes no root,
estimate, confidence interval, or p-value to Experiment~B. The stopping rule
was completion of the fixed 40-root Cartesian matrix; no interim analysis,
sequential testing, result-dependent root selection, or early stopping was
permitted.

Earlier in the research program, one launcher execution was discarded
effect-blind after the launcher incorrectly treated legal operating-system PID
reuse as duplicate process identity. No outcome or method ranking from that
execution entered estimation or interpretation. In Experiment~B, 11 legal
bare-PID reuses produced 3{,}829 distinct bare PIDs, whereas all 3{,}840
host--PID--start-time process instances and canonical run UUIDs remained
unique. Bare PID alone was therefore not used as an integrity gate.

\section{Protocol and reproducibility provenance}
\label{app:provenance}

\paragraph{Artifact availability.}
The artifact containing the implementation, frozen experiment manifests,
integrity checks, analysis scripts, and figure-generation code is publicly
available at
\url{https://github.com/TJ050512/Context-Aware-Refresh-and-Recall}.
The paper is self-contained; the artifact is provided to support
reproducibility and is not required to assess the central claims.

\paragraph{Prespecification and reporting.}
The controller definitions, complete policy matrix, root list, estimands,
inference procedure, multiplicity family, non-inferiority rule, stopping rule,
and audit gates were internally specified, content-hashed, and frozen before
the fresh-root Experiment~B matrix was executed. The prespecified analysis
was run only after the complete integrity audit and was required to be
reported regardless of direction.

This internal freeze was not a public preregistration. The non-inferiority
comparison against \exactdense{} remained the primary analysis, whereas the
sparse-policy comparisons, throughput--call operating points, and recall
ablation were prespecified secondary analyses. These secondary results do not
replace the unsupported primary claim.

\paragraph{Content-hash provenance.}
Before execution, the Experiment~B protocol, configuration, implementation
freeze, environment attestation, and preflight evidence were sealed using
SHA-256. After execution, the integrity report, machine-readable analysis,
human-readable report, generated figures, and complete run archive were
separately content-hashed.

The final machine-readable analysis is
\path{reports/same_call_confirmation_b_analysis.json}, with digest
\texttt{ccea\hspace{0pt plus .05em}b3d6\hspace{0pt plus .05em}2390\hspace{0pt plus .05em}d6a1\hspace{0pt plus .05em}acd1\hspace{0pt plus .05em}c5ee\hspace{0pt plus .05em}3e78\hspace{0pt plus .05em}ff20\hspace{0pt plus .05em}4885\hspace{0pt plus .05em}1a20\hspace{0pt plus .05em}c448\hspace{0pt plus .05em}796f\hspace{0pt plus .05em}968f\hspace{0pt plus .05em}212d\hspace{0pt plus .05em}b0fb\hspace{0pt plus .05em}428b}.
The complete run archive has digest
\texttt{6acf\hspace{0pt plus .05em}741f\hspace{0pt plus .05em}7ac4\hspace{0pt plus .05em}6045\hspace{0pt plus .05em}8558\hspace{0pt plus .05em}f189\hspace{0pt plus .05em}2030\hspace{0pt plus .05em}b460\hspace{0pt plus .05em}72fa\hspace{0pt plus .05em}438e\hspace{0pt plus .05em}59f6\hspace{0pt plus .05em}3919\hspace{0pt plus .05em}6fee\hspace{0pt plus .05em}394a\hspace{0pt plus .05em}5d36\hspace{0pt plus .05em}58e0}.

The artifact includes the experiment manifests, source and
configuration hashes, ledger checks, controller-name mapping, analysis
scripts, and figure-generation scripts. Its machine-readable outputs also
contain all 40 root effects, their median, workload/map/scenario
decompositions, and leave-one-root-out means committed by the frozen protocol.

\end{document}